# Multiscale atmospheric information improves high-resolution AI prediction of regional high-impact weather

Shijin Yuan, Ao Li, Bin Mu[*], Bo Qin[*], Tianyu Shen, Yuxuan Chen, & Xingzhou Wang

School of Computer Science and Technology, Tongji University, Shanghai 201804, China

[*]Correspondence: Bin Mu and Bo Qin (binmu@tongji.edu.cn; boqin@tongji.edu.cn)

## Abstract

Accurate prediction of high-impact weather requires capturing both large-scale atmospheric conditions and the energy cascade processes that shape fine-scale atmospheric structures. This requirement challenges existing global AI weather forecasting models and motivates the development of high-resolution regional models. Here, we constructed a 0.1° dataset through dynamical downscaling and developed Tianxing-RHRES, a regional AI model that efficiently integrates information associated with cross-scale energy transport to predict atmospheric states at 0.1° spatial resolution and 6-h intervals. Compared with ERA5, the downscaled dataset better represents extreme weather events and fine-scale atmospheric structures. Tianxing-RHRES outperforms Aurora and IFS-HRES for most variables and lead times and better reproduces the intensity and structural evolution of typhoons, heatwaves, Meiyu fronts and Northeast China cold vortices. Background feature-replacement experiments reveal that Tianxing-RHRES adaptively captures the large-scale circulation features, fine-scale local signals and energy cascade processes linking them required for accurate prediction of extreme-event intensity. These findings demonstrate that high-quality data are a prerequisite for skillful AI weather prediction, while more appropriate modeling strategies can further enhance forecast skill.

## Introduction

The formation and evolution of regional high-impact weather involve interactions among dynamical and thermodynamic processes across multiple spatial and temporal scales. For example, typhoon tracks are largely controlled by large-scale environmental steering flows[1], whereas intensity evolution is closely linked to inner-core thermodynamic structure, moisture transport and air-sea interactions. Heatwave formation and persistence are influenced by anomalous large-scale circulation, while local intensity and spatial heterogeneity are further modulated by lower-tropospheric thermodynamic processes, topography and land-atmosphere interactions[2]. Such multiscale interactions are widespread in weather systems such as the East Asian Meiyu front and Northeast China cold vortices[3,4]. Accurate prediction of regional high-impact weather therefore requires capturing the coupling between large-scale atmospheric conditions and local fine-scale physical processes[5].

These demanding requirements challenge AI weather forecasting models such as Pangu-Weather, GraphCast, FuXi and Tianxing[6–17]. Their ability to reproduce fine-scale weather structures and the intensity of extreme events is majorly constrained by the resolution of training data[18–20]. Increasing the spatial resolution of global models can help alleviate these limitations. For example, Aurora achieves 0.1° global weather forecasting through large-scale pretraining and high-resolution fine-tuning[21]. However, the scarcity of high-resolution training data and high computational costs constrain the further development of such models. Regional AI models offer a computationally efficient alternative by concentrating high-resolution prediction on specific geographical domains[22]. Nevertheless, regional models still require high-resolution training data. To this end, dynamical downscaling[23] leverages the ability of numerical models to represent atmospheric dynamical and thermodynamic processes, providing fine-scale information that coarse-resolution data cannot adequately resolve.

Beyond the need for high-resolution training data, a key challenge is incorporating coarse-resolution background information into regional forecasts. The regional atmosphere is an open system continuously influenced by large-scale circulation and atmospheric motions beyond the domain. Existing approaches fall into four categories. (1) Statistical downscaling. These methods reconstruct fine-scale regional structures from coarse-resolution forecasts[24–26] but lack explicit learning of regional weather evolution, potentially introducing temporal discontinuities. (2) Forecast-guided prediction. High-resolution regional forecasts are guided and constrained by coarse-resolution forecasts valid at the target time[27,28] but may inherit their systematic biases. (3) Coarse-resolution lateral boundary forcing. Lateral boundary updates[22,29] provide spatially limited information that may not propagate effectively into the domain interior. (4) Joint global–regional modeling. Existing models combine global background information with historical regional states[30,31] but do not explicitly disentangle background signals across scales, making it difficult to distinguish how large-scale circulation and smaller-scale environmental signals each modulate the location, intensity and local structure of regional weather systems. A key unresolved scientific question in AI weather forecasting is therefore how data-driven models can capture cross-scale dynamical links between the global atmospheric environment and regional weather evolution and translate the predictability inherent in atmospheric states across spatial scales into fine-scale regional forecast skill[32].

To address these challenges, we first dynamically downscaled ERA5 reanalysis data[33] using MPAS[34] to generate a 0.1° regional dataset covering East Asia and the western North Pacific for 2016–2025. We then developed Tianxing-RHRES, an AI forecasting model that integrates global and regional features across multiple scales. Tianxing-RHRES extracts multiscale background features from Tianxing’s global forecasts, spatially aligns them with regional features and combines them through gated fusion. The two models advance synchronously to produce 0.1° regional forecasts up to 120 h ahead.

Results show that MPAS-based dynamical downscaling improves the representation of extreme weather events and fine-scale atmospheric structures relative to ERA5. Tianxing-RHRES outperforms Aurora and IFS-HRES for most evaluated variables, as well as regional models trained on the same dataset using statistical downscaling (Tianxing-DS) or target-time forecast guidance (Tianxing-Guide), and improves high-impact weather forecasts, particularly event intensity. Feature-intervention experiments further reveal how small- and large-scale features from global background fields influence the intensity and spatial distribution of typhoons and heatwaves in high-resolution forecasts, supporting the multiscale design of Tianxing-RHRES. They offer new perspectives on understanding the links between the global atmospheric environment and fine-scale regional weather evolution and on developing AI forecasting models with enhanced capabilities to represent physical processes.

# Results

## Representation of regional high-impact weather in dynamically downscaled data

ERA5 systematically underestimates tropical cyclone intensity, particularly for stronger storms (blue line in Fig. 1a). This bias partly explains why 0.25° AI forecasting models trained on ERA5 underestimate typhoon intensity[20]. We used MPAS to dynamically downscale 10 years of ERA5 data (2016–2025) to 10 km resolution, improving the representation of most atmospheric variables. Here, we focus on surface variables associated with typhoons and heatwaves. The resulting dataset alleviates the intensity bias, especially for storms with maximum wind speeds $\geq 24.5 \text{ m s}^{-1}$ (orange line in Fig. 1a). During heatwaves, ERA5 underestimates daily maximum temperature by 1.37 °C on average, whereas both the mean bias and the center of the bias distribution are closer to zero in the MPAS dataset (Fig. 1d, e). These improvements provide more reliable training data for AI forecasts of high-impact weather.

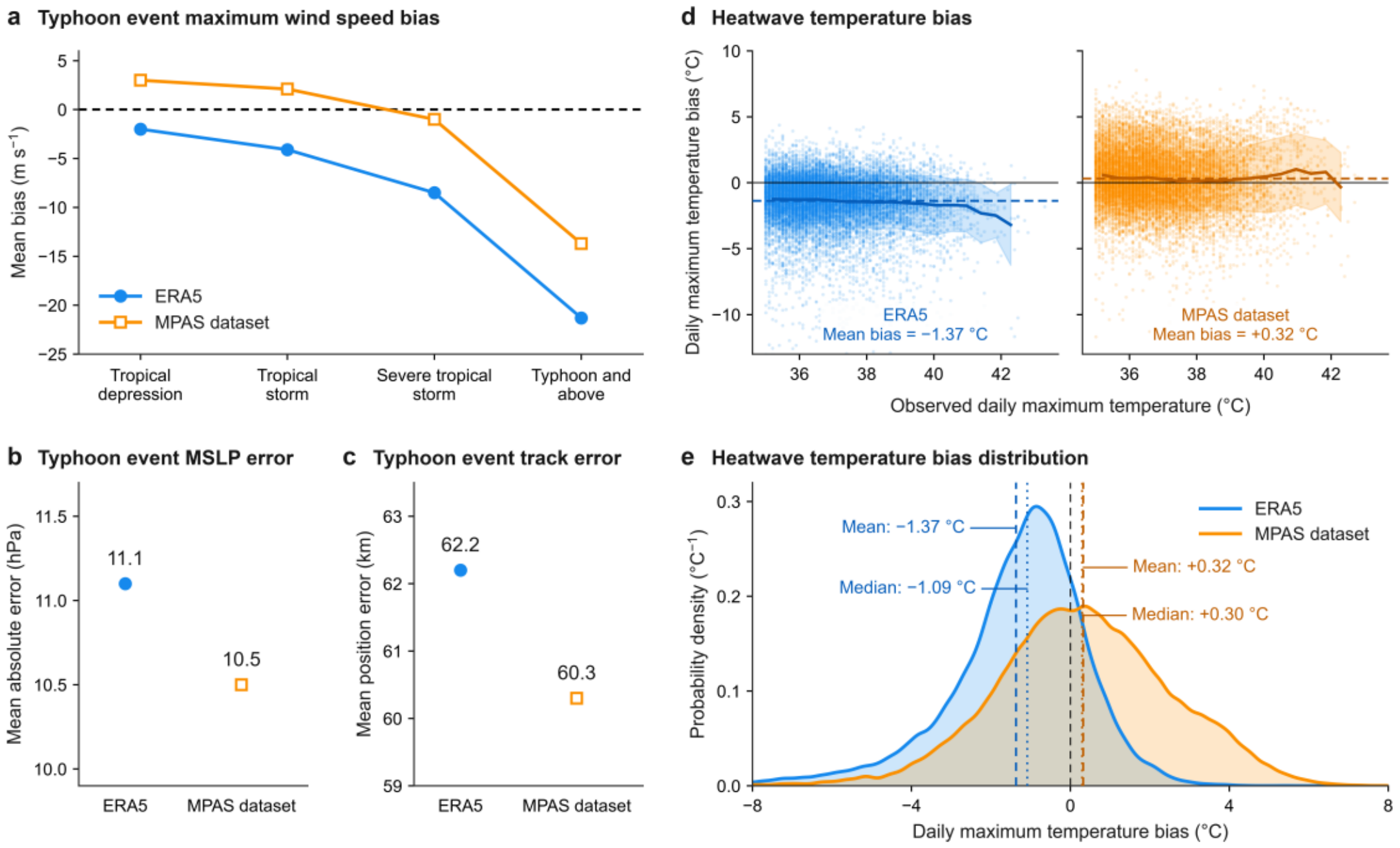

**Fig. 1 Evaluation of the representation of typhoons and heatwaves in ERA5 and the high-resolution MPAS dataset.** ERA5 is shown in blue and the MPAS dataset in orange. The China Meteorological Administration (CMA) best-track dataset[35,36] (a–c) and CN-AEBench station observations (d, e) serve as the reference data. **a**, Mean bias in maximum 10 m wind speed by intensity category. The categories are tropical depression (10.8–17.1 $\text{m s}^{-1}$), tropical storm (17.2–24.4 $\text{m s}^{-1}$), severe tropical storm (24.5–32.6 $\text{m s}^{-1}$) and typhoon or higher (≥32.7 $\text{m s}^{-1}$). **b**, Mean absolute error in central sea-level pressure. **c**, Mean tropical cyclone position error. **d**, Bias in daily maximum temperature. Solid lines show the mean bias as a function of observed daily maximum temperature, with shading indicating ±1 standard deviation. Horizontal dashed lines indicate the overall mean bias for each dataset. **e**, Probability density distributions of daily maximum temperature bias. Vertical dashed and dotted lines indicate the mean and median biases, respectively. Positive biases indicate overestimation, whereas negative biases indicate underestimation.

## Regional weather prediction under multiscale global atmospheric conditioning

We evaluated the performance of Tianxing-RHRES in 2025 against five models at 0.1° resolution: two regional models using statistical downscaling (Tianxing-DS) and target-time forecast guidance (Tianxing-Guide), a regional autoregressive model without global background input (CTRL), and the global AI model Aurora and numerical model IFS-HRES. The comparison also included AIFS[37] and Tianxing, two global AI models operating at 0.25° resolution.

Forecast errors in regional models accumulate rapidly during autoregressive forecasting without continuously updated external background and boundary information, as shown by the CTRL curves (blue-gray dash-dotted lines) in Fig. 2. Incorporating global background information markedly slows error growth in all three Tianxing regional models.

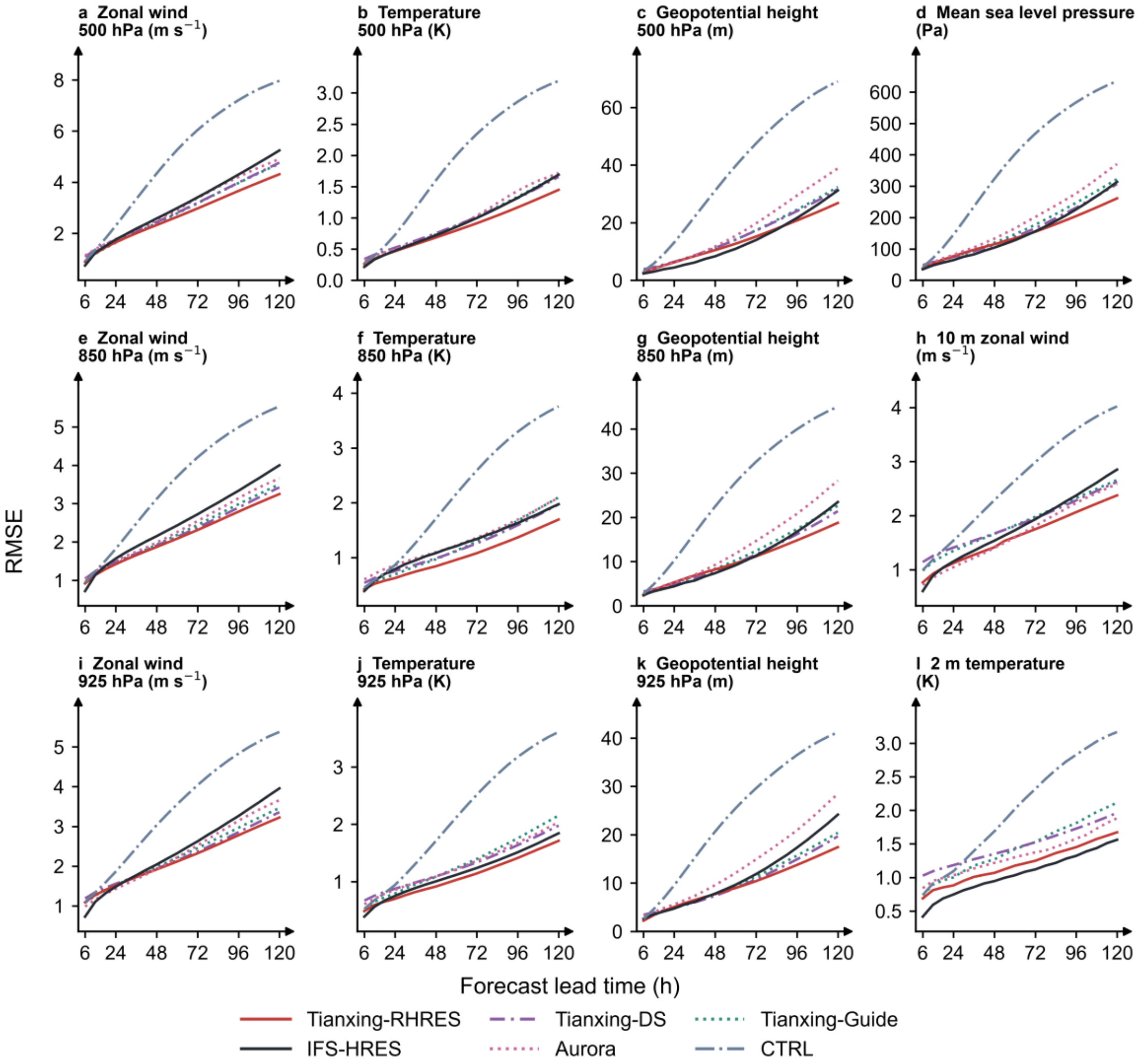

**Fig. 2 Forecast skill of six weather forecasting models at 0.1° resolution.** Each panel shows the latitude-weighted root-mean-square error (RMSE) on the 2025 test set for lead times from 6 to 120 h at 6-h intervals. The first three columns show zonal wind (**a, e, i**), temperature (**b, f, j**) and geopotential height (**c, g, k**) at 500, 850 and 925 hPa from top to bottom. The fourth column shows mean sea level pressure (**d**), 10 m zonal wind (**h**) and 2 m temperature (**l**). Tianxing-RHRES incorporates multiscale global background information. Tianxing-DS (statistical downscaling) and Tianxing-Guide (forecast-guided autoregressive prediction) both use the regional subset of Tianxing’s forecast valid at the target time. CTRL is a regional autoregressive model without global background input. The global benchmarks are Aurora, an AI forecasting model, and IFS-HRES, ECMWF’s high-resolution numerical weather prediction model.

Across lead times of 6–120 h, Tianxing-RHRES achieves lower RMSE than Aurora and IFS-HRES for most variables, while IFS-HRES has the lowest RMSE for 2 m temperature. The improvements over Tianxing-DS and Tianxing-Guide are most evident for temperature at pressure levels, mid- to upper-level geopotential height, lower- to mid-level relative humidity and most surface variables (Supplementary Fig. 1). Tianxing-RHRES also outperforms the 0.25° global models Tianxing and AIFS for most variables (Supplementary Fig. 2).

# Prediction of the intensity, structure and evolution of regional high-impact weather

We evaluated the forecast skill of Tianxing-RHRES for four types of high-impact weather. This section focuses on typhoons and heatwaves, while Supplementary Sections 3.4 and 3.5 cover Meiyu fronts and Northeast China cold vortices.

## Evaluation on typhoon cases

Ragasa was the strongest typhoon in the western North Pacific in 2025, while Matmo was the strongest typhoon to make landfall in mainland China that year. Forecasts were initialized at 12 UTC on 17 September and 00 UTC on 1 October, respectively, and evaluated against CMA best-track data. All six models capture the northwestward tracks of both typhoons reasonably well (Fig. 3b, e). Tianxing-RHRES achieves the lowest mean track errors for both typhoons, with 83.2 km for Ragasa and 64.9 km for Matmo.

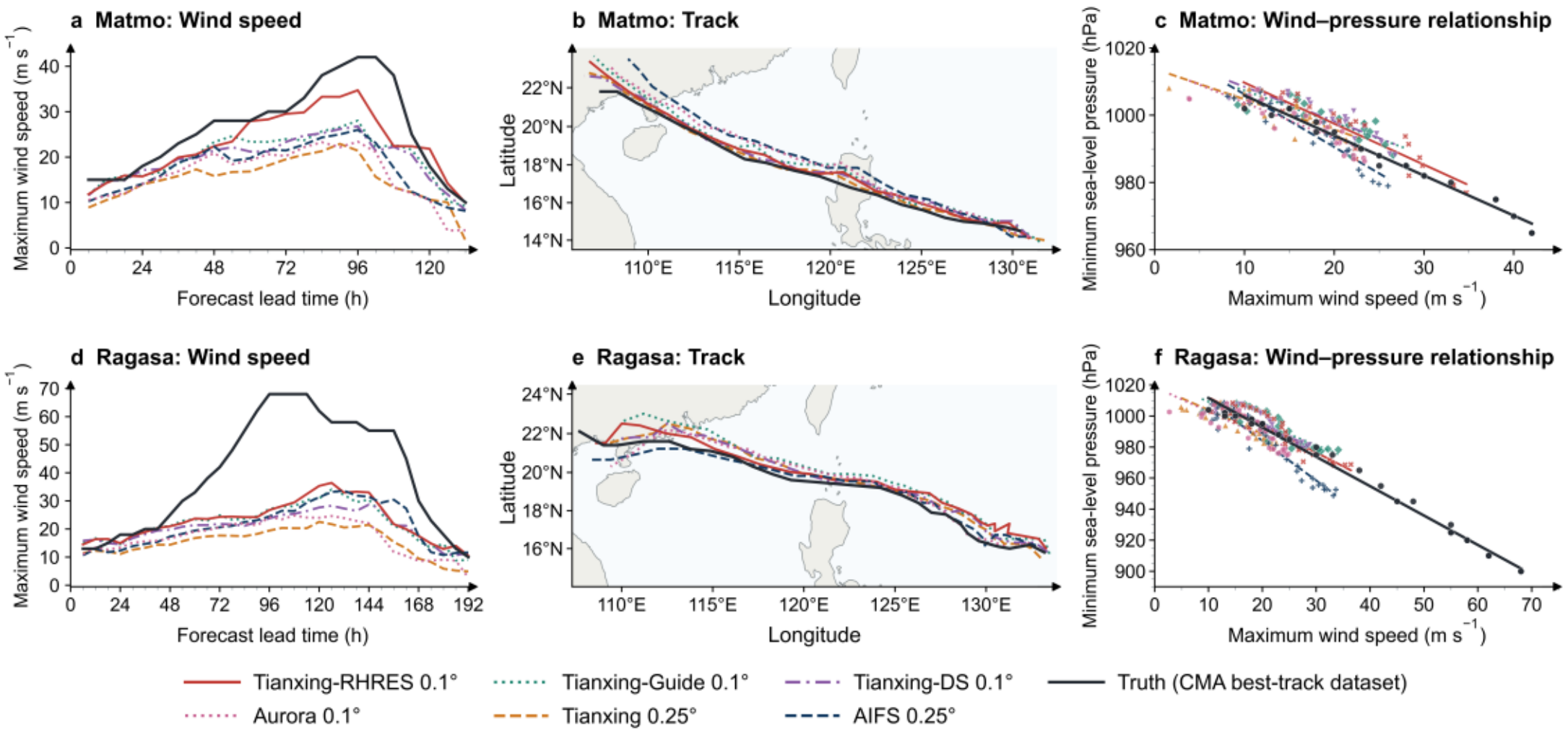

**Fig. 3 Intensity and track forecasts for Typhoons Matmo and Ragasa.** Panels **a–c** show forecasts for Matmo and **d–f** for Ragasa. **a, d**, Maximum 10 m wind speed as a function of forecast lead time. **b, e**, Typhoon tracks. **c, f**, Wind–pressure relationships, with points representing paired values of maximum 10 m wind speed and minimum sea-level pressure at each time and lines indicating the corresponding linear fits.

In contrast, the models differ markedly in their intensity forecasts. Tianxing and Aurora substantially underestimate maximum wind speeds in both typhoons, whereas the three regional models trained on the MPAS dataset (Tianxing-RHRES, Tianxing-DS and Tianxing-Guide) better capture their intensification (Fig. 3a, d). Tianxing-RHRES achieves the lowest mean absolute error in maximum 10 m wind speed. AIFS performs relatively well for Ragasa but predicts a lower peak wind speed than Tianxing-RHRES. For both typhoons, Tianxing-RHRES also most closely reproduces the observed wind–pressure relationship, as indicated by the slopes of the linear fits (Fig. 3c, f). Further details are provided in Supplementary Section 3.2.

## Evaluation on heatwave events

Extreme heat affected many parts of China in 2025[38–40]. Based on station observations, we identified 128 widespread heatwave days and evaluated forecasts at lead times of 1–5 days. Tianxing-RHRES maintains the lowest RMSE over the first four days and performs comparably to Tianxing-Guide, AIFS and Aurora on day 5 (Fig. 4a).

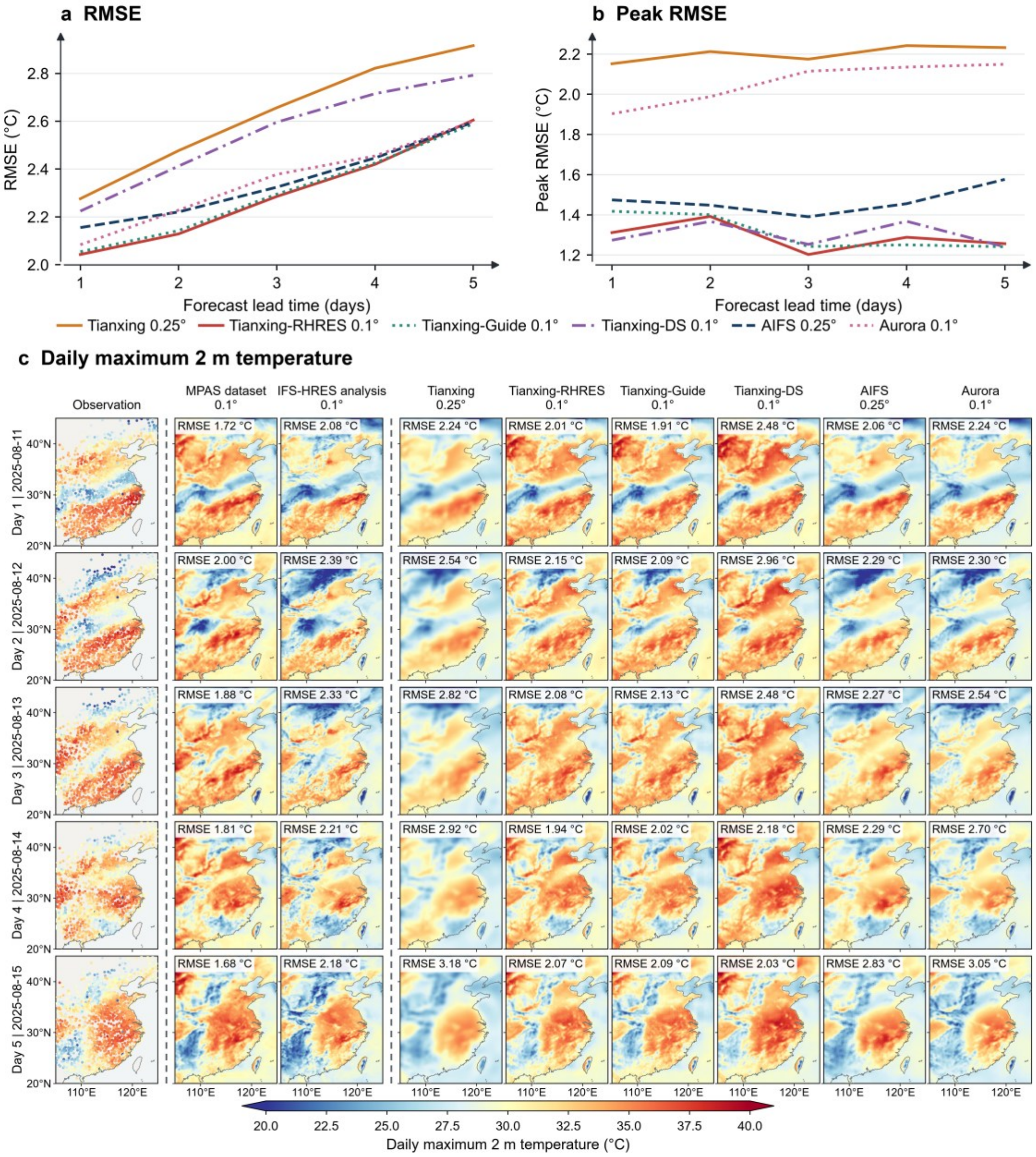

**Fig. 4 Evaluation of daily maximum 2 m temperature forecasts during heatwaves.** Model forecasts were bilinearly interpolated to station locations and evaluated against station observations. Panels **a** and **b** show RMSE for forecast days 1–5 across 128 heatwave days in 2025. **a**, RMSE of daily maximum 2 m temperature. **b**, RMSE of regional peak temperature, defined as the highest daily maximum temperature across all stations. **c**, Spatial distributions of daily maximum 2 m temperature during the heatwave of 11–15 August 2025 (one row per day, from top to bottom). From left to right, columns show station observations (points) and gridded temperatures from the MPAS dataset, IFS-HRES analyses and model forecasts. Forecasts were initialized at 06 UTC on 10 August. RMSE values were calculated using the same 1,476 stations for all gridded fields.

Figure 4c shows the spatial evolution of daily maximum 2 m temperature during the heatwave of 11–15 August 2025. The MPAS dataset captures the narrowing of the cool band between the northern and southern hot regions and the subsequent concentration of extreme heat in the east, with lower station-based RMSE than the IFS-HRES analyses on all five days. All three Tianxing-based regional models trained on MPAS data have a lower five-day RMSE than Aurora, which was trained on IFS-HRES data. Tianxing produces the smoothest forecast fields. Tianxing-DS (purple dash-dotted line) achieves lower RMSE for regional peak temperatures than Tianxing (orange solid line) across all five forecast days (Fig. 4b). However, the two models exhibit similar patterns of error growth in daily maximum 2 m temperature with increasing lead time (Fig. 4a).

## Scale-dependent roles of global atmospheric information in regional weather prediction

To investigate how global atmospheric information at different scales influences regional forecasts, we conducted ablation experiments for Typhoon Matmo and the heatwave of 11–15 August 2025. With the Tianxing-RHRES model as the baseline, we replaced selected background features with their climatological counterparts obtained using the frozen encoder. The four single-branch experiments targeted the original encoded features (W/o 1°), the outputs of the two depthwise separable convolutional branches with dilation rates of 1 (W/o 3°) and 3 (W/o 7°), and the output of the global self-attention branch (W/o 10°). In the combined experiment (W/o 3° + 7° + 10°), only the original encoded features remained unchanged.

## Typhoon Matmo in 2025

Figure 5 shows that as the receptive field expands from local convolutions to global self-attention, background information exerts a progressively weaker influence on typhoon core thermodynamic structure and intensity forecasts and a stronger influence on the environmental steering flow and track forecasts. W/o 1° and W/o 3° substantially reduce core-mean column-integrated moist static energy and suppress typhoon intensification (orange and green lines in Fig. 5a, c). At lead times of 78–96 h, the reductions relative to Tianxing-RHRES are 13.84 and 22.03 MJ $m^{-2}$ in W/o 1° and W/o 3°, respectively, compared with 9.82 and 9.39 MJ $m^{-2}$ in W/o 7° and W/o 10° (Fig. 5e). Maximum wind speeds in the latter two experiments are also closer to the baseline.

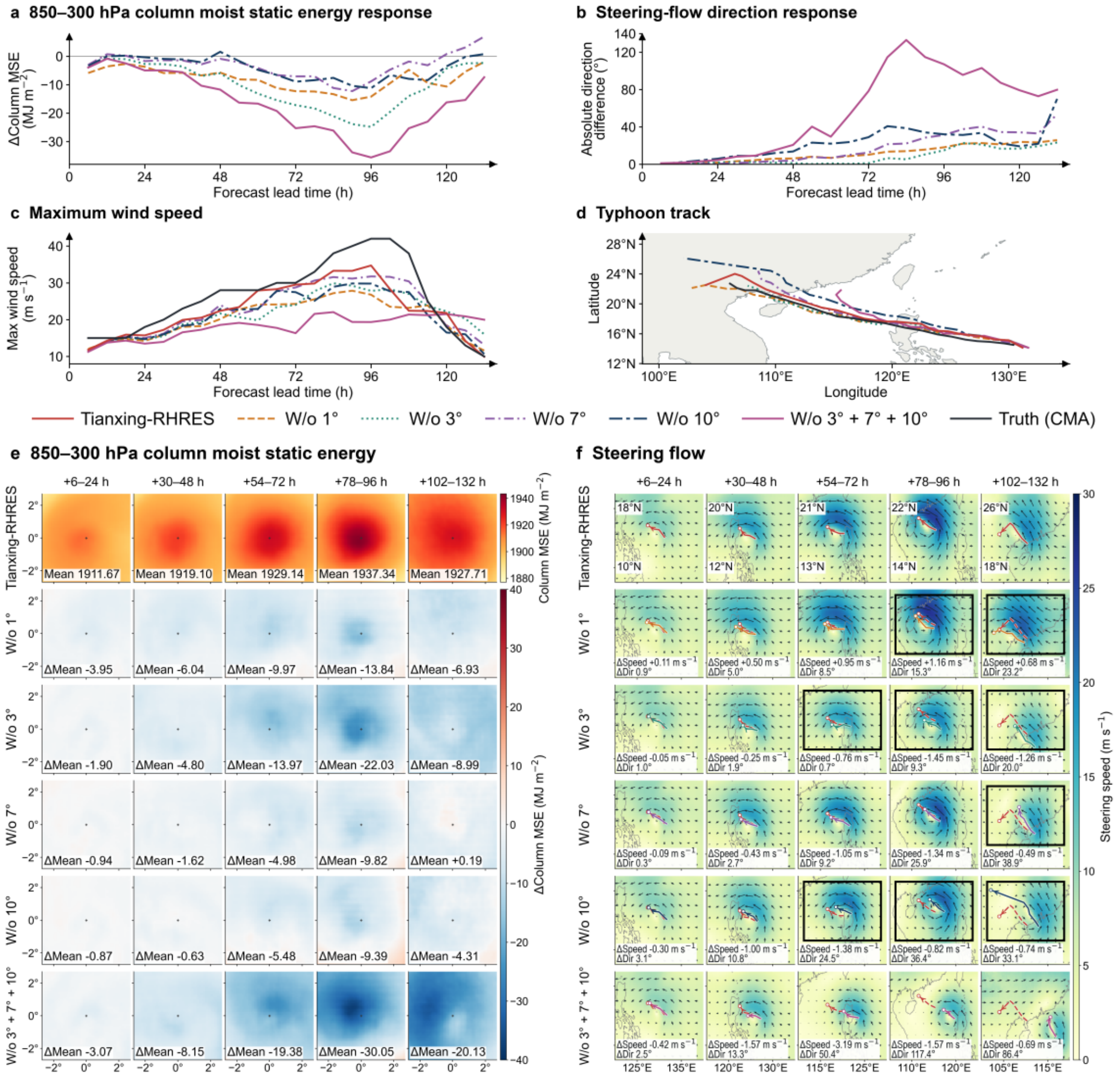

**Fig. 5 Sensitivity of Typhoon Matmo forecasts to background features at different spatial scales.** Tianxing-RHRES serves as the baseline. **a**, Changes in core-mean column-integrated moist static energy relative to the baseline. Moist static energy is integrated from 850 to 300 hPa and averaged within 100 km of the typhoon center. **b**, Absolute differences in steering-flow direction relative to the baseline. **c**, Maximum 10 m wind speed as a function of forecast lead time. **d**, Typhoon tracks. The shared legend applies to panels **a–d. e**, Typhoon-centered maps of column-integrated moist static energy. The top row shows the baseline fields and the remaining rows show differences (experiment minus baseline). Mean and ΔMean denote the corresponding core averages. **f**, Environmental steering flow. Color shading indicates steering-flow speed, and black arrows represent wind vectors. Colored lines trace the typhoon track during each forecast period, with arrowheads indicating the direction of motion. ΔSpeed and ΔDir denote the period-mean speed difference and mean absolute directional difference relative to the baseline, respectively.

Typhoon motion is closely linked to the large-scale environmental steering flow[1]. Changes in this flow (especially those in the black boxes in Fig. 5f) explain the track differences among the experiments (Fig. 5b, d). In W/o 1°, the westward steering component strengthens and the northward component weakens slightly, yielding a track farther west and south than the baseline. In W/o 3°, the steering direction changes little, but both the westward and northward components weaken, resulting in slower westward progression. The westward steering component weakens more markedly in W/o 7° and W/o 10°. In W/o 10°, this is accompanied by a marked strengthening of the northward component at +30–96 h, corresponding to a greater delay in westward progression and a more northward track.

## Heatwave of 11–15 August 2025

To identify the sources of forecast error during the heatwave, we decomposed the mean squared error (MSE) of daily maximum temperature following Murphy[41].

$$MSE = (\bar{F} - \bar{R})^2 + (\sigma_F - \sigma_R)^2 + 2\sigma_F\sigma_R(1 - r) \tag{1}$$

Here, $\bar{F}$ and $\bar{R}$ are the spatial means of the forecast and reference fields, $\sigma_F$ and $\sigma_R$ are their spatial standard deviations, and $r$ is their spatial correlation coefficient. The three terms quantify errors associated with the regional mean temperature, the amplitude of spatial variability and the spatial pattern, respectively.

As the spatial coverage of background features increases, spatial-pattern differences account for a progressively larger fraction of the total MSE increase, while the contribution of the mean temperature bias decreases (Supplementary Fig. 8). The contribution of spatial-pattern differences rises from 65.7% in W/o 1° to 81.1% in W/o 3°, 85.0% in W/o 7° and 94.5% in W/o 10°. Conversely, the contribution of the mean temperature bias declines from 24.8% to −1.4%.

Changes in near-surface temperature are broadly associated with changes in lower-tropospheric thermodynamic structure (Fig. 6a, b, d, e). In W/o 1°, the 925–700 hPa potential-temperature difference decreases over much of the region, and regional-mean 2 m temperature remains below the baseline throughout the forecast. In W/o 3°, the potential-temperature difference generally increases, accompanied by more pronounced near-surface warming towards the end of the forecast. The regional mean temperature response remains relatively weak in W/o 7° and W/o 10° at longer lead times.

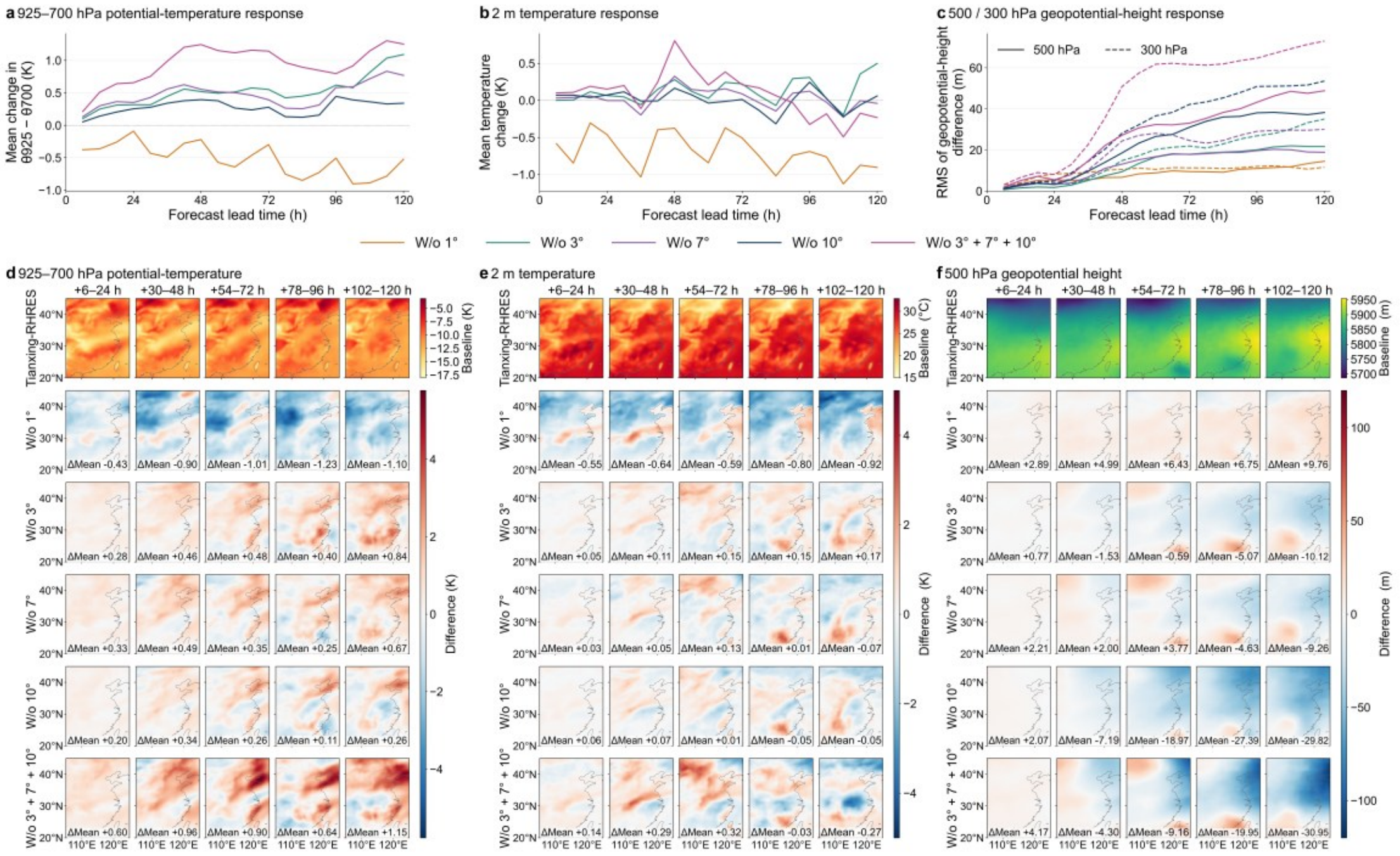

**Fig. 6 Sensitivity of heatwave forecasts to background features at different spatial scales.** Tianxing-RHRES serves as the baseline. **a**, Change in the regional-mean potential temperature difference between 925 and 700 hPa ($\theta_{925\,\mathrm{hPa}} - \theta_{700\,\mathrm{hPa}}$). **b**, Change in regional-mean 2 m temperature. Positive values indicate warming and negative values indicate cooling. **c**, Root-mean-square differences in geopotential height at 500 hPa (solid lines) and 300 hPa (dashed lines). **d**, Spatial distribution of the 925–700-hPa potential temperature difference. **e**, Spatial distribution of 2 m temperature. **f**, Spatial distribution of 500-hPa geopotential height. In **d–f**, the top row shows the baseline fields and the remaining rows show differences (experiment minus baseline). ΔMean denotes the regional mean of each difference field.

Among the four single-branch experiments, W/o 10° produces the strongest mid- to upper-tropospheric circulation response. Root-mean-square differences in geopotential height at 500 and 300 hPa relative to the baseline increase markedly with lead time, whereas those in W/o 1° remain comparatively small (Fig. 6c). In W/o 10°, widespread decreases in 500-hPa geopotential height partially coincide with changes in lower-tropospheric thermodynamic structure and near-surface temperature (Fig. 6d–f). These results suggest that the global self-attention branch primarily influences mid- to upper-tropospheric circulation and the spatial distribution of near-surface temperature, with a limited effect on regional-mean temperature.

## Discussion

Accurate prediction of regional high-impact weather depends on both the quality of the training data and the representational capacity of the model. We dynamically downscaled ERA5 using MPAS to construct a high-resolution dataset that better represents regional high-impact weather. Using this dataset, we developed Tianxing-RHRES, a regional AI forecasting model that integrates multiscale global background information and achieves high forecast skill at lead times of up to 120 h.

Tianxing-RHRES provides 0.1° forecasts of 70 variables over an 80° × 80° domain. The number of variables is comparable to that of 0.25° global forecasting models, enabling the representation of diverse weather processes beyond typhoons. The model captures the spatial distribution and evolution of extreme heat and reproduces key features of Meiyu fronts and Northeast China cold vortices, which influence regional precipitation and severe convection in China.

Our experiments highlight the importance of background information from broader spatial scales and the global circulation in predicting the spatial structure and movement of weather systems, even within a regional forecast domain. Background features with smaller receptive fields exert a stronger influence on local thermodynamic structure and intensity, whereas those with broader spatial coverage have a greater influence on environmental circulation, storm tracks and spatial temperature patterns. These scale-dependent effects highlight the ability of Tianxing-RHRES to capture interactions between global atmospheric conditions and regional weather processes, offering insights into how AI forecasting models can better represent physical processes. These gains in forecast skill are also underpinned by the high-quality MPAS training data.

One limitation of Tianxing-RHRES is that it still underestimates the intensity of super typhoons. As shown in Supplementary Figs. 3 and 4, both the MPAS dataset and IFS-HRES analyses exhibit a negative bias in peak typhoon wind speeds, particularly for Ragasa. The representation of extreme intensity and associated physical mechanisms in the 0.1° training data may therefore constrain the model’s generalization to extreme events[42–44]. Moreover, deterministic training with a mean squared error loss tends to smooth forecast fields and attenuate local extremes[18,20,45,46]. Incorporating scalar targets for tropical cyclone intensity into the loss function may help alleviate these intensity biases[47,48].

Tianxing-RHRES currently provides only deterministic forecasts and cannot quantify forecast uncertainty. The contrasting responses of typhoon track and intensity to climatological feature replacement provide insights into how background uncertainty may propagate into regional forecasts, although these experiments do not directly quantify the model’s sensitivity to small initial perturbations. Future work will extend this framework to probabilistic forecasting[49] and investigate how uncertainties in the global background and regional initial conditions jointly influence regional weather evolution[50,51].

# Methods

## Data

Typhoon track and intensity forecasts were evaluated against the China Meteorological Administration (CMA) tropical cyclone best-track dataset[35,36] and heatwave forecasts against 2 m temperature observations from CN-AEBench L1. We generated the high-resolution regional dataset by dynamically downscaling ERA5 with the MPAS-A model (version 4.0)[34,52]. The dataset spans 2016–2025 and covers 10°S–70°N and 80°E–160°E on a regular 0.1° latitude–longitude grid. Supplementary Section 2 describes its construction, and Fig. 1 presents its evaluation.

We used the initialization data sources specified in the original publications for each model. Tianxing was initialized with ERA5 reanalysis fields, whereas Tianxing-DS used regional forecasts from Tianxing as input. Tianxing-RHRES and Tianxing-Guide used high-resolution fields generated by dynamical downscaling with the ERA5-driven MPAS model as their regional initial conditions. AIFS and Aurora[21] were initialized with the initial fields from ECMWF IFS and IFS-HRES analysis fields, respectively.

## Model inputs and outputs

Tianxing-RHRES uses 0.1° regional atmospheric fields and concurrent 0.25° global background fields at two consecutive times 6 h apart, together with static geographical fields and temporal information, to predict the regional atmospheric state 6 h ahead. Both sets of atmospheric fields contain 70 variables. Table 1 lists the input and output variables and auxiliary information. We used data from 2016–2023 for training, 2024 for validation and 2025 for testing.

**Table 1 Input and output variables of Tianxing-RHRES**

| Category | Variable | Role |
| --- | --- | --- |
| Single level | Mean sea level pressure | Input (0.25° and 0.1°)<br>Output (0.1°) |
| | 10 m zonal/meridional winds | |
| | 2 m temperature | |
| | Surface pressure | |
| Upper-air<br>(13 pressure levels)* | Geopotential height | |
| | Temperature | |
| | Zonal/meridional wind | |
| | Relative humidity | |
| Static variables | Orography | Input (0.1°) |
| | Land–sea mask | |
| Temporal information | Hour of day and day of year | Input |

*50, 100, 150, 200, 250, 300, 400, 500, 600, 700, 850, 925, and 1000 hPa.

## Model training

We standardized each forecast variable at each grid point as follows:

$$\tilde{x}_{c,i} = \frac{x_{c,i} - \mu_{c,i}}{\max\left(\delta_{c,i}, 10^{-6}\right)} \tag{2}$$

where $c$ and $i$ index the forecast variable and grid point, respectively, and $\mu_{c,i}$ and $\delta_{c,i}$ denote the corresponding temporal mean and standard deviation.

We first trained the model for single-step 6-h prediction by minimizing the latitude-weighted mean squared error in standardized space:

$$\mathcal{L} = \frac{\sum_{c=1}^{C} \sum_{i=1}^{N} \cos \varphi_i \left(\hat{x}_{c,i} - \tilde{x}_{c,i}\right)^2}{C \sum_{i=1}^{N} \cos \varphi_i} \tag{3}$$

where $\hat{x}_{c,i}$ and $\tilde{x}_{c,i}$ denote the standardized forecast value and training target, respectively, and $C = 70$ is the number of forecast variables, $N$ is the number of regional grid points, and $\varphi_i$ is the latitude of grid point $i$. All variables were weighted equally, and the loss was averaged over each batch.

To improve autoregressive forecasting at longer lead times, we fine-tuned the model in two successive stages with forecast horizons of 24 and 48 h. The fine-tuning loss was averaged over all forecast steps:

$$\mathcal{L}_{FT} = \frac{1}{K} \sum_{k=1}^{K} \mathcal{L}_k \tag{4}$$

where $\mathcal{L}_k$ denotes the loss at forecast step $k$, and $K$ was set to 4 and 8 for the two fine-tuning stages. We retained the full computational graph throughout each autoregressive rollout and performed a single backward pass using the aggregated loss. Supplementary Section 5 provides further training details.

## Tianxing-RHRES architecture

Tianxing-RHRES separately encodes regional atmospheric fields and global background fields at each input time and integrates multiscale global features into regional features through geographically aligned gated fusion (Fig. 7). The fused features from both input times are concatenated and projected before entering a Swin Transformer-based encoder–processor–decoder[53]. The model predicts the 6-h increment in the regional atmospheric state and adds it to the latest regional field to generate the forecast. Supplementary Section 4 describes the architectures of Tianxing-RHRES, Tianxing-DS, Tianxing-Guide and CTRL.

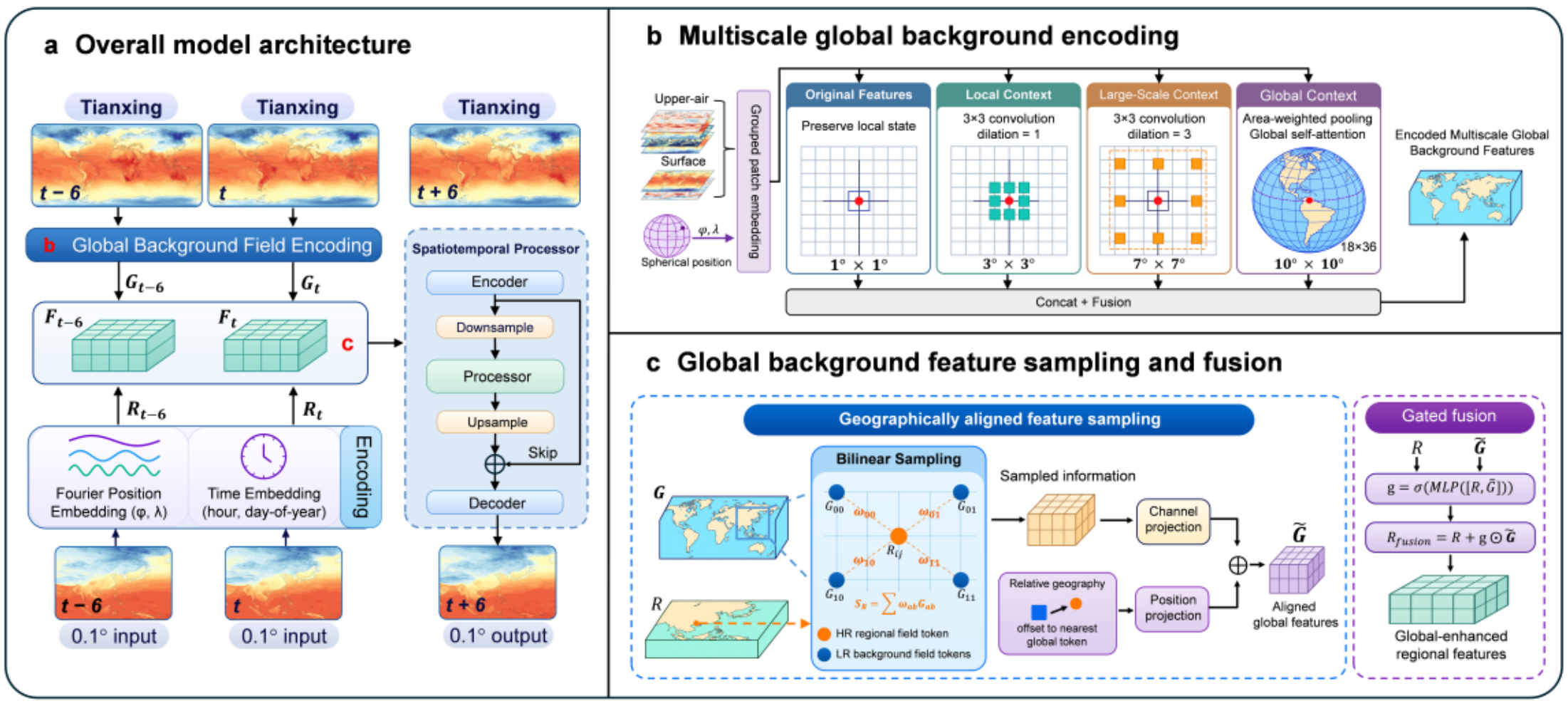

**Fig. 7 Architecture of Tianxing-RHRES. a**, Overall architecture. Regional and global background fields at two consecutive times are separately encoded and fused. A Swin Transformer-based encoder–processor–decoder generates a 0.1° regional forecast 6 h ahead. **b**, Multiscale global background encoding. Four parallel branches retain the original features, apply depthwise separable convolutions with two different dilation rates, or perform global self-attention. Their outputs are concatenated and fused. **c**, Global background feature sampling and gated fusion. Bilinear sampling, channel projection and relative positional encoding align global features with regional features, which are subsequently combined through gated residual fusion.

## Multiscale global background encoding

The global background encoder uses $4 \times 4$ patches grouped by physical variable, with all pressure levels of each upper-air variable processed together (Fig. 7b). Upper-air and surface features are fused and augmented with spherical positional encoding based on the sines and cosines of latitude and longitude to obtain the initial background features $X$.

Four parallel branches extract multiscale information. The first retains $X$. Two convolutional branches apply $3 \times 3$ depthwise separable convolutions[54,55] with dilation rates of 1 and 3 to produce $X_{local}$ and $X_{large}$, respectively. The global self-attention branch pools $X$ onto an $18 \times 36$ grid using cosine latitude weighting, applies two self-attention layers[56] and upsamples the resulting features to their original spatial resolution to obtain $X_{global}$. The four outputs are concatenated along the channel dimension and fused to obtain the multiscale global background features:

$$G = \mathcal{F}\left(Concat\left[X, X_{local}, X_{large}, X_{global}\right]\right) \tag{5}$$

where $\mathcal{F}$ consists of a $1 \times 1$ convolution, normalization, and a nonlinear transformation.

## Geographically aligned feature sampling and fusion

To align global and regional features at different spatial resolutions, Tianxing-RHRES uses latitude–longitude-based sampling and gated fusion, avoiding the computational cost of dense cross-attention (Fig. 7c). Global features are bilinearly sampled at regional patch centers, projected onto the regional feature space and augmented with relative positional encoding:

$$\tilde{G}_r = P_g\left(\sum_{q \in \mathcal{N}(r)} w_{rq} G_q\right) + P_p(\delta_r) \tag{6}$$

where $\mathcal{N}(r)$ denotes the four global feature locations neighboring regional location $r$, $w_{rq}$ denotes the bilinear sampling weights, and $P_g$ and $P_p$ denote the feature and position projections, respectively. The relative position vector $\delta_r$ contains the latitude offset, the longitude offset scaled by the cosine of latitude, and the corresponding distance between the regional patch center and the nearest global patch center.

The aligned background features $\tilde{G}_r$ and regional features $R_r$ jointly determine the gating weights for residual fusion:

$$\mathrm{g}_r = \sigma\left(MLP\left[R_r, \tilde{G}_r\right]\right), F_r = R_r + \mathrm{g}_r \odot \tilde{G}_r \tag{7}$$

where $\sigma$ is the sigmoid function and $\odot$ denotes element-wise multiplication. The gating weights regulate the contribution of global background information at each spatial location and feature channel.

## Data availability

ERA5 reanalysis data are available from the Copernicus Climate Data Store (https://cds.climate.copernicus.eu/). Operational IFS analysis data and IFS-HRES forecast data are available through the ECMWF data platform (https://www.ecmwf.int/en/forecasts/datasets/set-i). The MPAS high-resolution dataset constructed in this study is available from the authors upon reasonable request. CN-AEBench L1 station observations are available at https://github.com/AIWeather126/CN-AEBench-Access/tree/main. The CMA tropical cyclone best-track dataset is available at https://tcdata.typhoon.org.cn/en/zjljsjj.html.

## Code availability

The code for Tianxing inference and Tianxing-RHRES forecasting and fine-tuning is publicly available at https://github.com/LiAo11111/Tianxing_RHRES.git.

## Funding

This study was supported in part by the Meteorological Joint Funds of the National Natural Science Foundation of China (grant nos. U2542211 and U2542212), in part by the Original Exploration Project of the National Natural Science Foundation of China (grant no. 42450163), and in part by the National Natural Science Foundation of China (grant nos. 42635009 and 42405147).

## Author contributions

S.Y., A.L. and B.Q. designed the study. B.M. and T.S. constructed, processed and analyzed the dataset. A.L., Y.C. and X.W. designed the model architecture and trained the model. A.L., S.Y. and B.Q. wrote the manuscript. All authors reviewed and commented on the manuscript.

## Competing interests

The authors declare no competing interests.

## Supplementary Information

## 1 Evaluation metrics

### 1.1 Forecast errors

Root-mean-square error (RMSE) was used to evaluate overall forecast performance, daily maximum 2 m temperature during heatwaves, equivalent potential temperature for the Meiyu front, and the horizontal and vertical structures of the Northeast China cold vortex:

$$RMSE = \sqrt{\frac{\sum_{i=1}^{N} w_i (F_i - O_i)^2}{\sum_{i=1}^{N} w_i}} \tag{S1}$$

where $F_i$ and $O_i$ are the forecast and reference values, respectively, $N$ is the number of valid paired samples, and $w_i$ is the sample weight. We used latitude weighting for the overall forecast evaluation and equal weights for the station-based evaluation and the Meiyu front and Northeast China cold vortex case studies. All errors were calculated in physical units.

In Fig. S1, we quantify the improvement of Tianxing-RHRES over the other regional models as the percentage reduction in RMSE:

$$S_{RMSE} = \frac{RMSE_{ref} - RMSE_{RHRES}}{RMSE_{ref}} \times 100\% \tag{S2}$$

For each variable, the reference is the model (Tianxing-Guide or Tianxing-DS) with the lower RMSE averaged over lead times of 6–120 h. Positive values indicate a reduction in error, and negative values indicate an increase.

## 1.2 Typhoon track and intensity errors

We evaluated the track and intensity forecasts for Matmo and Ragasa against CMA best-track data using mean track error and the mean absolute error in maximum 10 m wind speed:

$$E_{track} = \frac{1}{N}\sum_{i=1}^{N} D_i \tag{S3}$$

$$E_{wind_{speed}} = \frac{1}{N}\sum_{i=1}^{N} \left|V_i^f - V_i^o\right| \tag{S4}$$

where $D_i$ is the great-circle distance in km between the forecast and observed typhoon centers at time $i$. $V_i^f$ and $V_i^o$ are the forecast and observed maximum 10 m wind speeds, respectively. $N$ is the number of evaluation times at 6-h intervals.

## 1.3 Heatwave peak temperature error

We bilinearly interpolated each model’s forecasts to station locations. For each day, we identified the highest daily maximum temperature across all stations separately for forecasts and observations. We then calculated the RMSE of regional peak temperature:

$$RMSE_{peak} = \sqrt{\frac{1}{N}\sum_{n=1}^{N} \left(T_{max,n}^f - T_{max,n}^o\right)^2} \tag{S5}$$

where $T_{max,n}^f$ and $T_{max,n}^o$ are the forecast and observed regional peak temperatures, respectively, for sample $n$, and $N$ is the number of samples.

## 1.4 Physical diagnostics

Column-integrated moist static energy over 850–300 hPa was used to diagnose the core thermodynamic response in the typhoon ablation experiments:

$$H = \frac{1}{g}\int_{300\text{ hPa}}^{850\text{ hPa}} \left(c_p T + gz + L_v q\right) dp \tag{S6}$$

where $c_p$ is the specific heat capacity of air at constant pressure, $T$ is temperature, $z$ is geopotential height, $L_v$ is the latent heat of vaporization, $q$ is specific humidity, and $g$ is gravitational acceleration. Pressure is expressed in Pa for the integration. The core region was defined as the area within 100 km of the typhoon center in each experiment, over which the area-weighted mean of column-integrated moist static energy was calculated.

The steering flow was calculated as the pressure-weighted mean horizontal wind over 850–300 hPa:

$$V_s = \frac{1}{p_b - p_t}\int_{p_t}^{p_b} (u, v)\, dp, \qquad p_t = 300\text{ hPa}, \qquad p_b = 850\text{ hPa} \tag{S7}$$

where $u$ and $v$ are the zonal and meridional wind components, respectively.

The potential temperature difference between 925 and 700 hPa was used to characterize the lower-tropospheric thermodynamic structure in the heatwave ablation experiments:

$$\theta_p = T_p \left(\frac{p_0}{p}\right)^{\frac{R_d}{c_p}}, \qquad D_\theta = \theta_{925\text{ hPa}} - \theta_{700\text{ hPa}} \tag{S8}$$

where $p_0 = 1000\text{ hPa}$ and $R_d$ is the gas constant for dry air.

## 2 High-resolution regional MPAS dataset

Dynamical downscaling was performed using the Model for Prediction Across Scales–Atmosphere (MPAS-A, version 4.0). MPAS-A is a nonhydrostatic atmospheric model based on an unstructured centroidal Voronoi mesh and C-grid staggering. It allows smooth transitions in grid resolution within a single global computational domain, enabling simulations of both global circulation and fine-scale regional structures. We used a 60–10 km mesh with the refined region centered at 30°N, 120°E. The model was configured with 41 atmospheric levels and 4 soil layers.

The model used a 90-s time step. The physical parameterizations included WSM6 cloud microphysics, Tiedtke convection, the YSU planetary boundary layer scheme, the Noah land surface model, the Monin–Obukhov surface layer scheme, and RRTMG longwave and shortwave radiation. Cloud microphysics, convection, and boundary layer processes were updated at each time step. The radiation schemes were called every 30 min, and sea surface temperature was updated every 6 h. To constrain the simulated evolution of the large-scale environment, we used the analysis-nudging four-dimensional data assimilation (FDDA) method proposed by Bullock et al. Above the boundary layer, potential temperature, horizontal wind, and water vapor mixing ratio were relaxed toward ERA5 reference fields with coefficients of $3.0 \times 10^{-4}$, $3.0 \times 10^{-4}$, and $3.0 \times 10^{-5}$ $s^{-1}$, respectively. The reference fields were updated every 6 h and linearly interpolated in time to obtain target values at each integration time step.

With this configuration, independent integrations were initialized from ERA5 every 6 h and run for a 24-h adjustment period. Only the final simulated fields were retained and bilinearly interpolated onto a regular 0.1° latitude–longitude grid covering 10°S–70°N and 80°E–160°E, yielding a high-resolution regional dataset at 6-h intervals for 2016–2025.

## 3 Model performance evaluation

### 3.1 Forecast skill

#### 3.1.1 Comparison of forecast performance among regional models

Figure S1 compares Tianxing-DS, Tianxing-Guide, and Tianxing-RHRES, which were trained on the same data. For each variable, the reference model is the one with the lower mean RMSE across all lead times (Tianxing-Guide or Tianxing-DS). Tianxing-RHRES shows its main advantages in pressure-level temperature, mid- to upper-level geopotential height, lower- to mid-level relative humidity, and most surface variables. In particular, the RMSE averaged over all lead times is reduced by 14.5 – 17.0% for temperature at levels between 850 and 1000 hPa, by 12.0 – 18.0% for geopotential height at levels between 50 and 500 hPa, and by 17.4% for 2 m temperature. Forecasts of lower- to mid-level relative humidity and 10 m winds also have lower errors across forecast lead times.

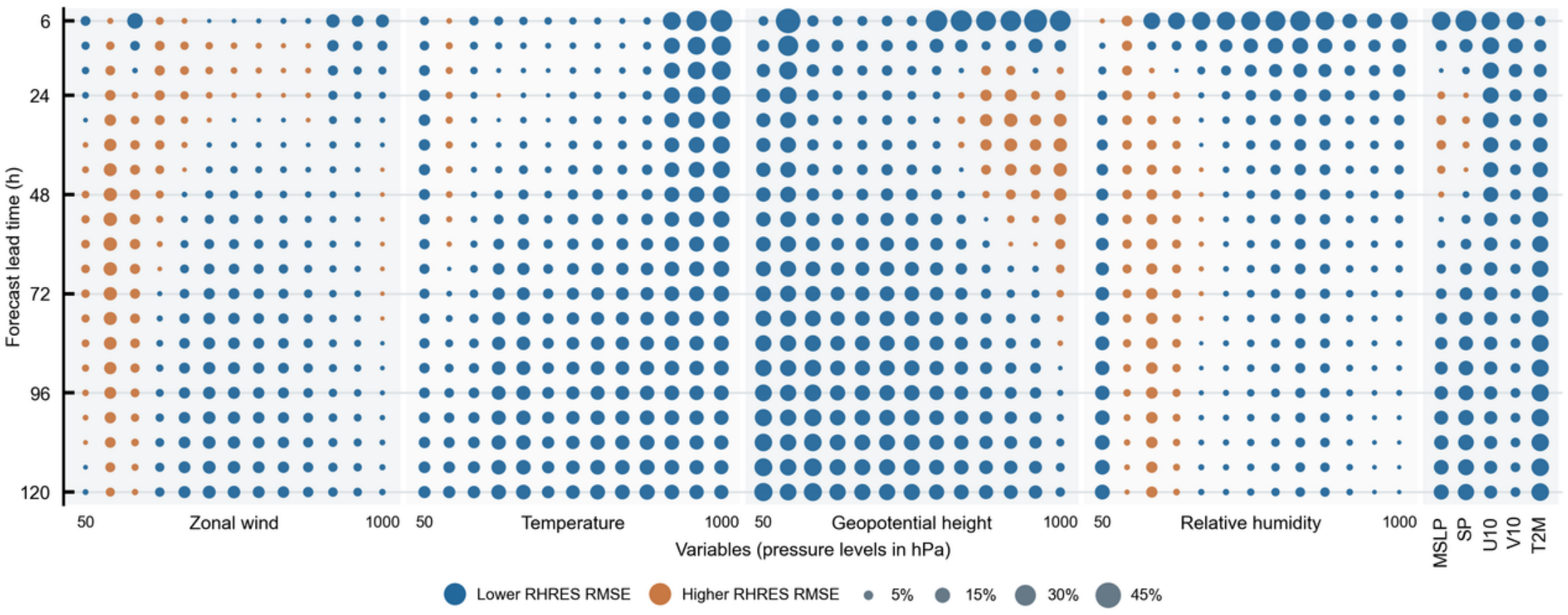

**Fig. S1 RMSE changes for Tianxing-RHRES relative to Tianxing-Guide and Tianxing-DS.** For each variable, the reference is the model (Tianxing-Guide or Tianxing-DS) with the lower RMSE averaged over all lead times. Blue and orange indicate that the RMSE of Tianxing-RHRES is lower and higher than that of the reference model, respectively. Bubble size represents the magnitude of the relative change.

### 3.1.2 Comparison of Tianxing-RHRES with models at 0.25° resolution

Compared with Tianxing, Tianxing-RHRES has lower RMSE for temperature at 500, 850, and 925 hPa and for 2 m temperature at all forecast lead times. It also improves forecasts of zonal wind at 500 and 850 hPa, geopotential height at 925 hPa, and mean sea level pressure. Compared with AIFS, Tianxing-RHRES performs better for temperature at 850 hPa and 2 m at short lead times and progressively gains an advantage for geopotential height and mean sea level pressure at longer lead times. At 120 h, Tianxing-RHRES has lower RMSE than AIFS for 9 of the 12 variables. Although AIFS retains lower errors for some variables, its 0.25° grid limits its representation of local fine-scale structures.

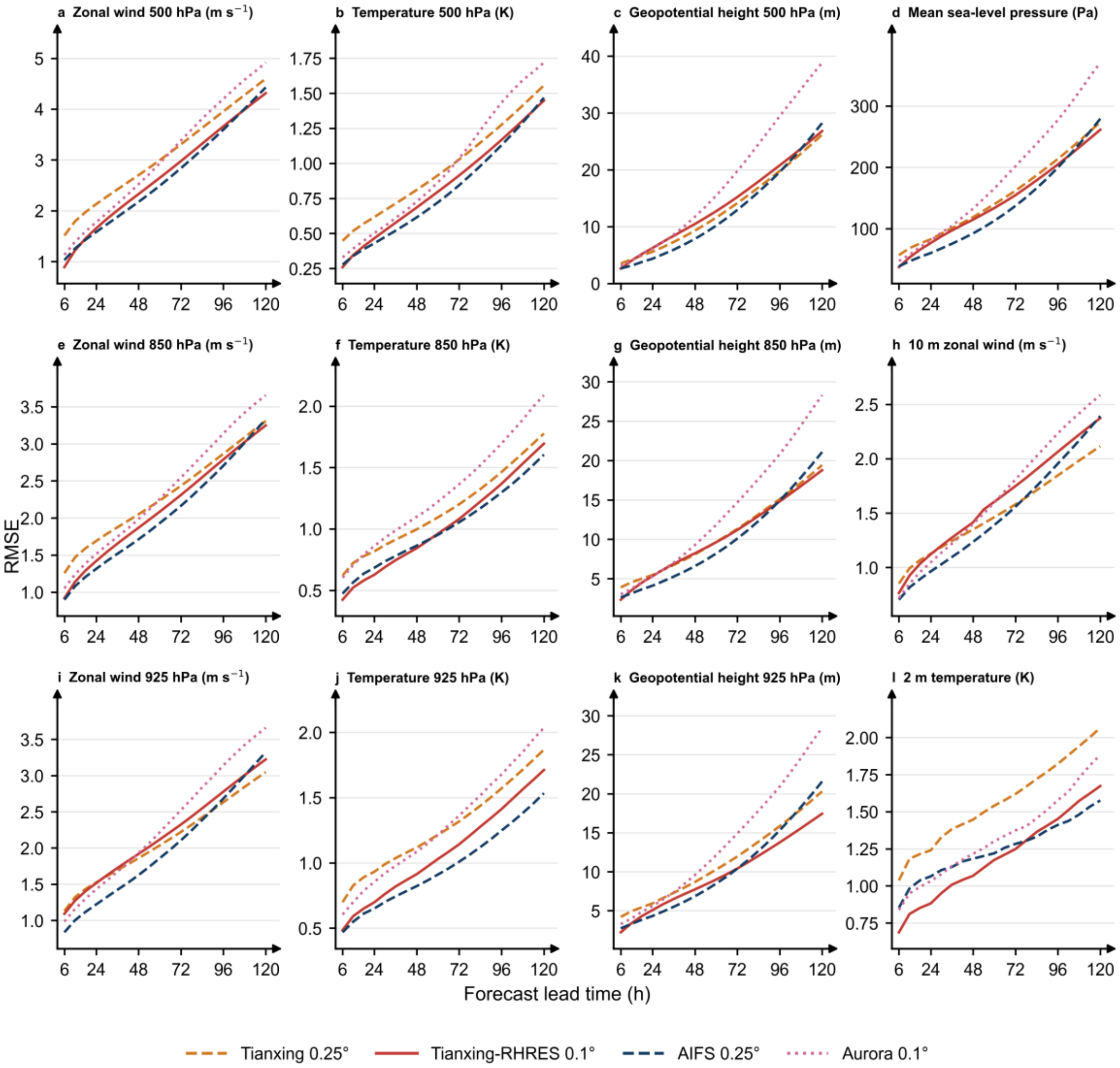

**Fig. S2 Overall forecast performance of Tianxing-RHRES and global models.** Tianxing-RHRES and Aurora at 0.1° resolution are compared with Tianxing and AIFS at 0.25° resolution. Each panel shows the RMSE of one of the 12 variables evaluated across all models over lead times of 6–120 h at 6-h intervals.

## 3.2 Typhoon case studies

### 3.2.1 Evolution of the wind field in Typhoon Matmo

Figure S3 shows the evolution of the 10 m wind field in Typhoon Matmo. Although the peak wind speed in the MPAS dataset is lower than that in the IFS-HRES analysis fields, MPAS more clearly captures the shape and asymmetry of the band of strong winds surrounding the eye, illustrating an advantage of dynamical downscaling. The core wind field predicted by Tianxing is weak and relatively smooth. Tianxing-DS, Tianxing-Guide, and Tianxing-RHRES all strengthen the winds near the center, with Tianxing-RHRES producing stronger winds in the typhoon core during typhoon intensification. At +84 and +96 h, the maximum wind speed predicted by Tianxing-RHRES exceeds that in the MPAS dataset and is closer to the CMA best-track estimate. Tianxing-Guide and Tianxing-DS, trained on the same data, do not reach comparable intensities at these two times. Together with the results in Fig. 5, these findings suggest that multiscale background feature extraction helps combine local thermodynamic and large-scale circulation information to improve typhoon intensity forecasts.

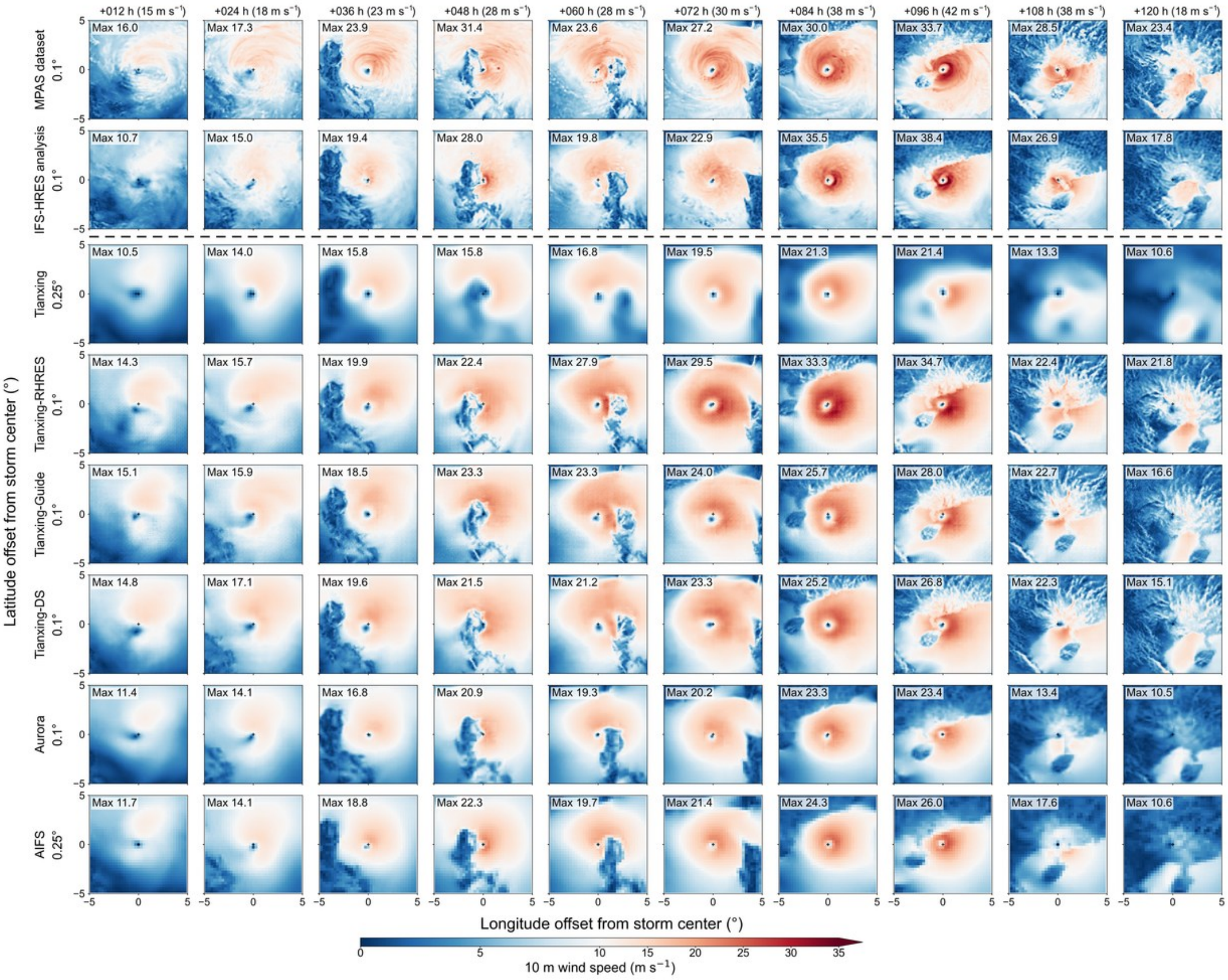

**Fig. S3 Evolution of the 10 m wind field in Typhoon Matmo.** The first row shows the high-resolution MPAS dataset constructed in this study, which provided training data for Tianxing-DS, Tianxing-Guide, and Tianxing-RHRES and regional initial conditions for the latter two models. The second row shows the IFS-HRES analysis fields used to initialize Aurora. The remaining rows show model forecasts initialized at 00 UTC on 1 October 2025. Columns correspond to lead times from +12 to +120 h at 12-h intervals. Each panel is centered on the typhoon, with the horizontal and vertical axes indicating longitude and latitude offsets, respectively. Shading represents 10 m wind speed. Values in parentheses in the column headings indicate the maximum wind speed from the CMA best-track data, and ‘Max’ denotes the maximum wind speed in the corresponding field. All wind speeds are in $\mathrm{m\ s^{-1}}$.

### 3.2.2 Evolution of the wind field in Typhoon Ragasa

Figure S4 shows the evolution of Ragasa’s wind field from +12 to +132 h. Although the MPAS dataset depicts the typhoon structure more clearly than the IFS-HRES analysis fields, its peak wind speeds are markedly lower. Nevertheless, Tianxing-RHRES, trained on MPAS data, predicts stronger winds in the typhoon core than Aurora. At +108 h, for example, the maximum wind speed predicted by Tianxing-RHRES is 33.7 $\mathrm{m\ s^{-1}}$, compared with 25.8 $\mathrm{m\ s^{-1}}$ for Aurora and 35.0 $\mathrm{m\ s^{-1}}$ for AIFS. All models underestimate the CMA best-track wind speed of 58 $\mathrm{m\ s^{-1}}$, highlighting the difficulty of predicting super typhoon intensity.

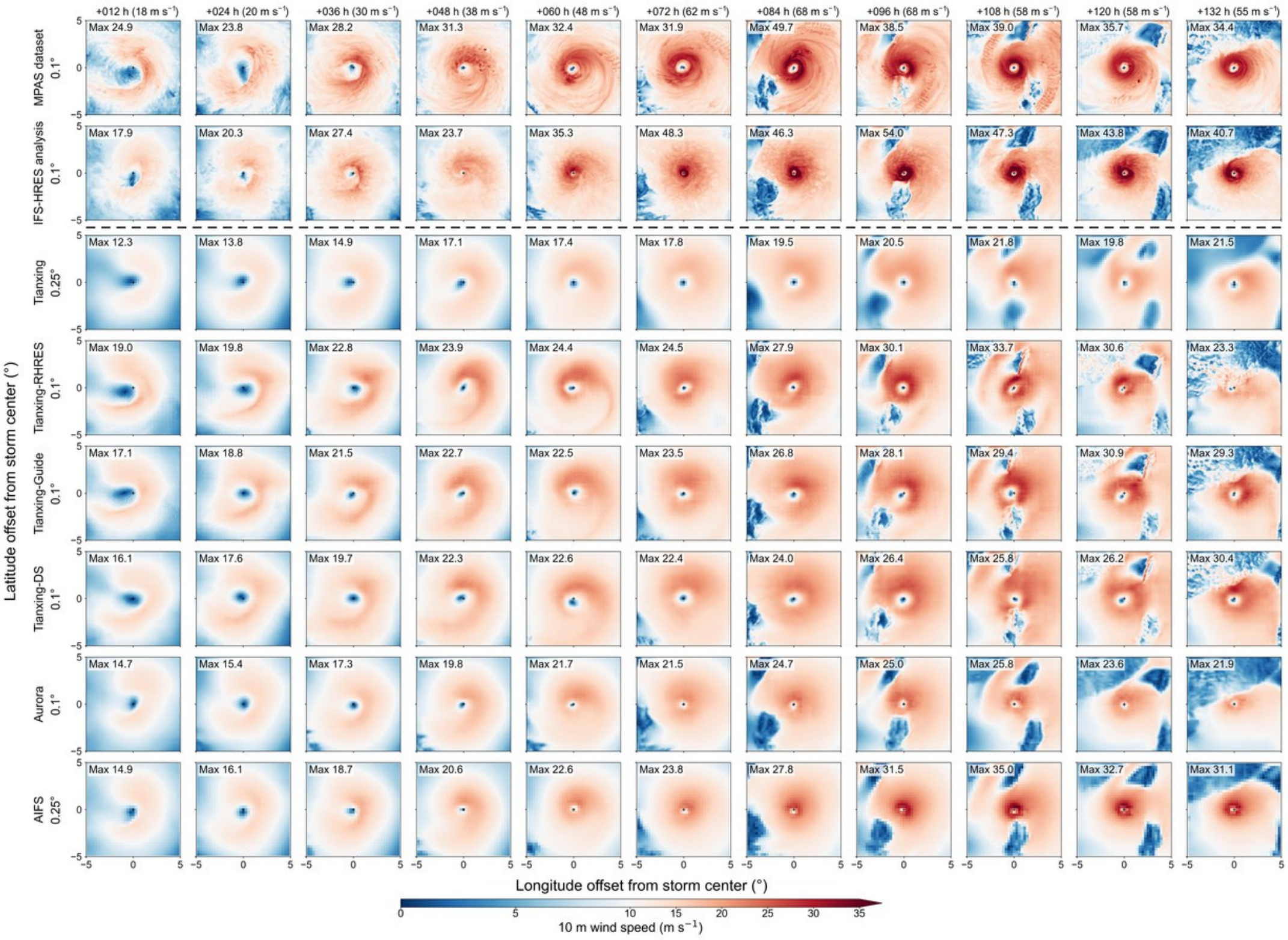

**Fig. S4 Evolution of the 10 m wind field in Typhoon Ragasa.** Columns correspond to lead times from +12 to +132 h. Coordinates and wind speed annotations are as in Fig. S3.

## 3.3 Additional heatwave case study

Figure S5 shows forecasts for the heatwave of 30 July – 3 August 2025, initialized at 06 UTC on 29 July. Both the MPAS dataset and IFS-HRES analysis fields capture the distribution of the main high-temperature regions, with a slightly lower five-day mean station-based RMSE for MPAS. The temperature field predicted by Tianxing is relatively smooth, and its underestimation of high temperatures increases with lead time. Tianxing-RHRES better preserves the intensity and spatial distribution of the high-temperature regions.

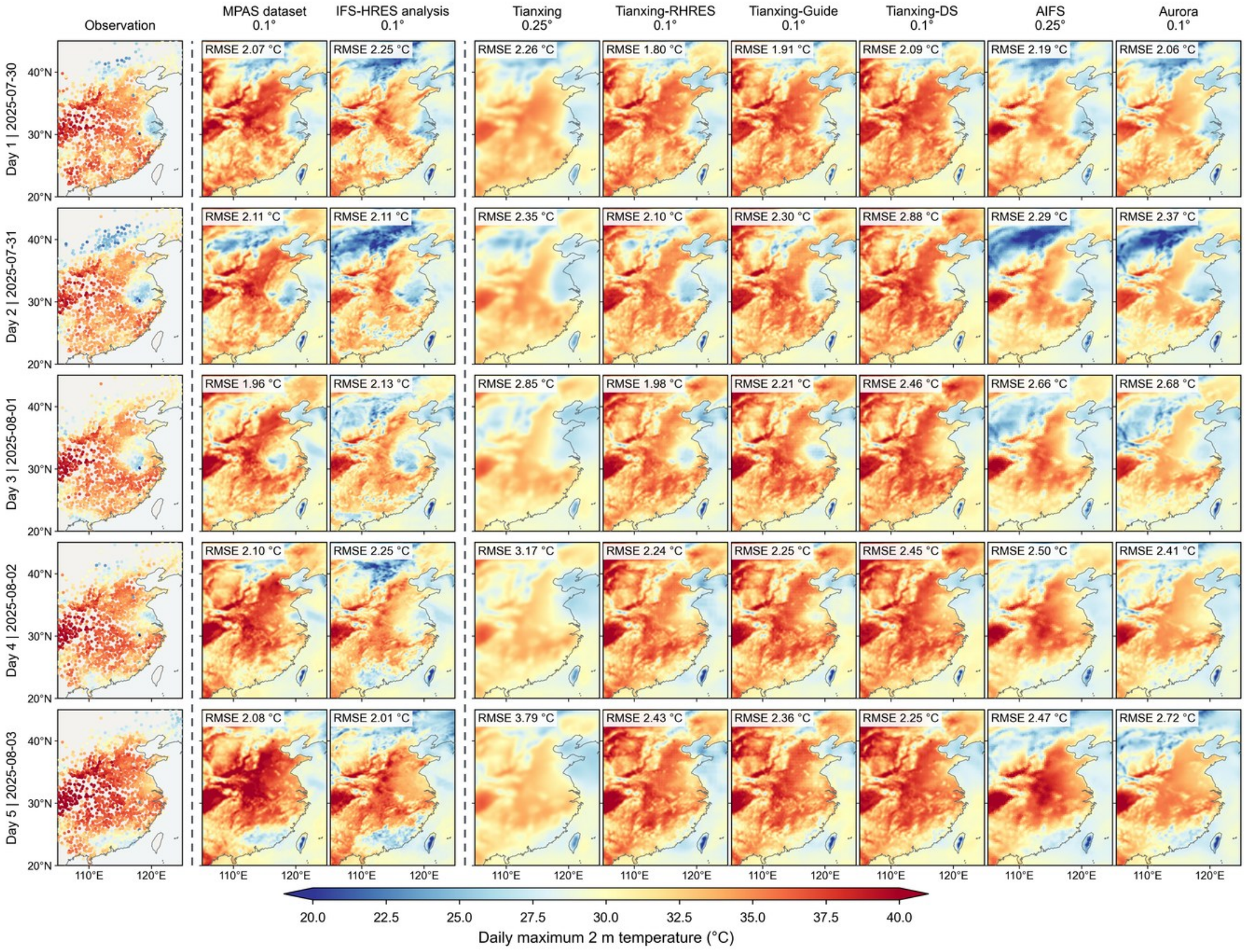

**Fig. S5 Spatial distribution of daily maximum 2 m temperature during the heatwave of 30 July – 3 August 2025.** Data arrangement and RMSE annotations are as in Fig. 4c.

## 3.4 Meiyu front case study

During 17–23 June 2025, the Meiyu front extending from Guizhou to the middle and lower reaches of the Yangtze River developed between a cold vortex over Mongolia and the western Pacific subtropical high. A weak intrusion of cold air on the rear flank of the cold vortex converged over the Sichuan Basin with warm, moist air transported by a southerly jet along the northwestern flank of the subtropical high, triggering a southwest vortex. Newly formed vortices along the warm shear line subsequently moved northeastward with the strengthening southwesterly jet, promoting the further expansion of the warm, moist air mass. In the absence of corresponding observations, we used MPAS data as the reference for Tianxing-DS, Tianxing-Guide and Tianxing-RHRES, which were trained on the same data. Figure S6 compares forecasts initialized at 00 UTC on 16 June with the reference fields at the same valid times. In the reference fields, the region of high equivalent potential temperature in the southwest extends northeastward with southerly to southwesterly flow, forming a frontal transition zone oriented southwest–northeast along its northern edge. Tianxing-RHRES reproduces the intensity and extent of the warm, moist region well and maintains the banded frontal structure beyond a lead time of 120 h, better capturing changes in the warm, moist region as cold, dry air advances southward.

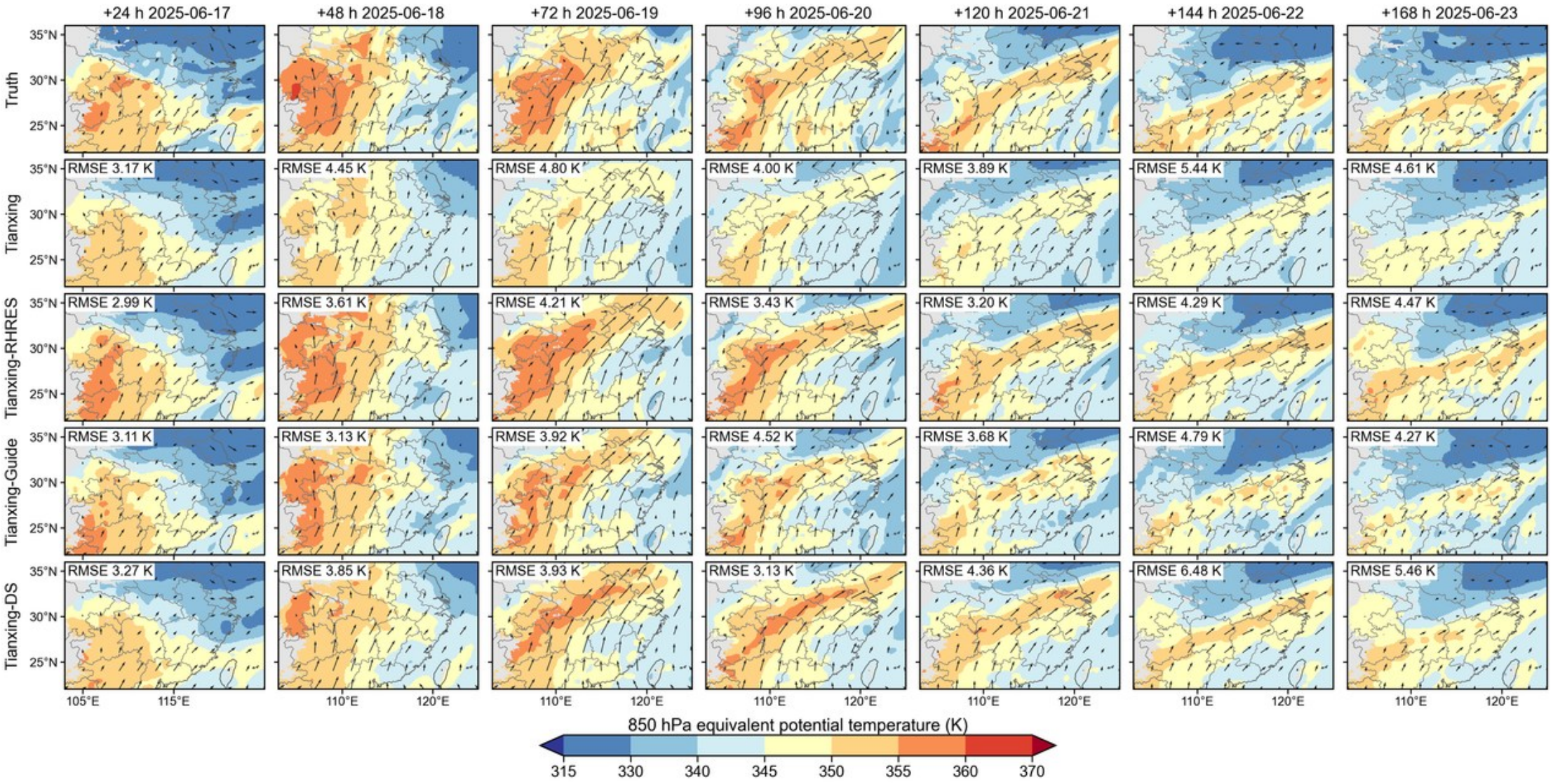

**Fig. S6 Evolution of the low-level structure of the Meiyu front during 17 – 23 June 2025.** The first row shows the MPAS reference fields, and the remaining rows show model forecasts initialized at 00 UTC on 16 June. Columns correspond to lead times from +24 to +168 h at 24-h intervals. Shading shows equivalent potential temperature at 850 hPa, and arrows show horizontal winds at the same level. Each forecast panel reports the RMSE of equivalent potential temperature. Tianxing-RHRES, Tianxing-Guide, and Tianxing-DS were evaluated against MPAS data at the same valid times, whereas Tianxing was evaluated against the corresponding ERA5 reanalysis data.

## 3.5 Northeast China cold vortex case study

The Northeast China cold vortex is an upper-level cold-core low-pressure system. The convergence of its cold air with surrounding warm, moist air can create favorable conditions for regional precipitation and convection. For the Northeast China cold vortex event of 18–21 June 2025, Fig. S7 compares forecasts initialized at 00 UTC on 17 June with reference fields at the same valid times. In the reference fields, the cold core at 500 hPa moves eastward with the closed low. A pronounced temperature gradient separates the cold core from the warm air to its east. The vertical cross-sections at 00 UTC on 20 June further show moist lower layers and dry upper layers near the cold core, whereas a deeper moist layer lies to its east. Equivalent potential temperature locally decreases with height in this eastern region, indicating potential convective instability. Overall, Tianxing-RHRES reproduces the shape of the cold core, the vertical humidity structure and the distribution of equivalent potential temperature in the reference fields more closely than Tianxing does. At 72 h, Tianxing-RHRES has the lowest RMSE for all three variables, with 0.97 K for 500-hPa temperature, 11.64% for relative humidity and 2.39 K for equivalent potential temperature.

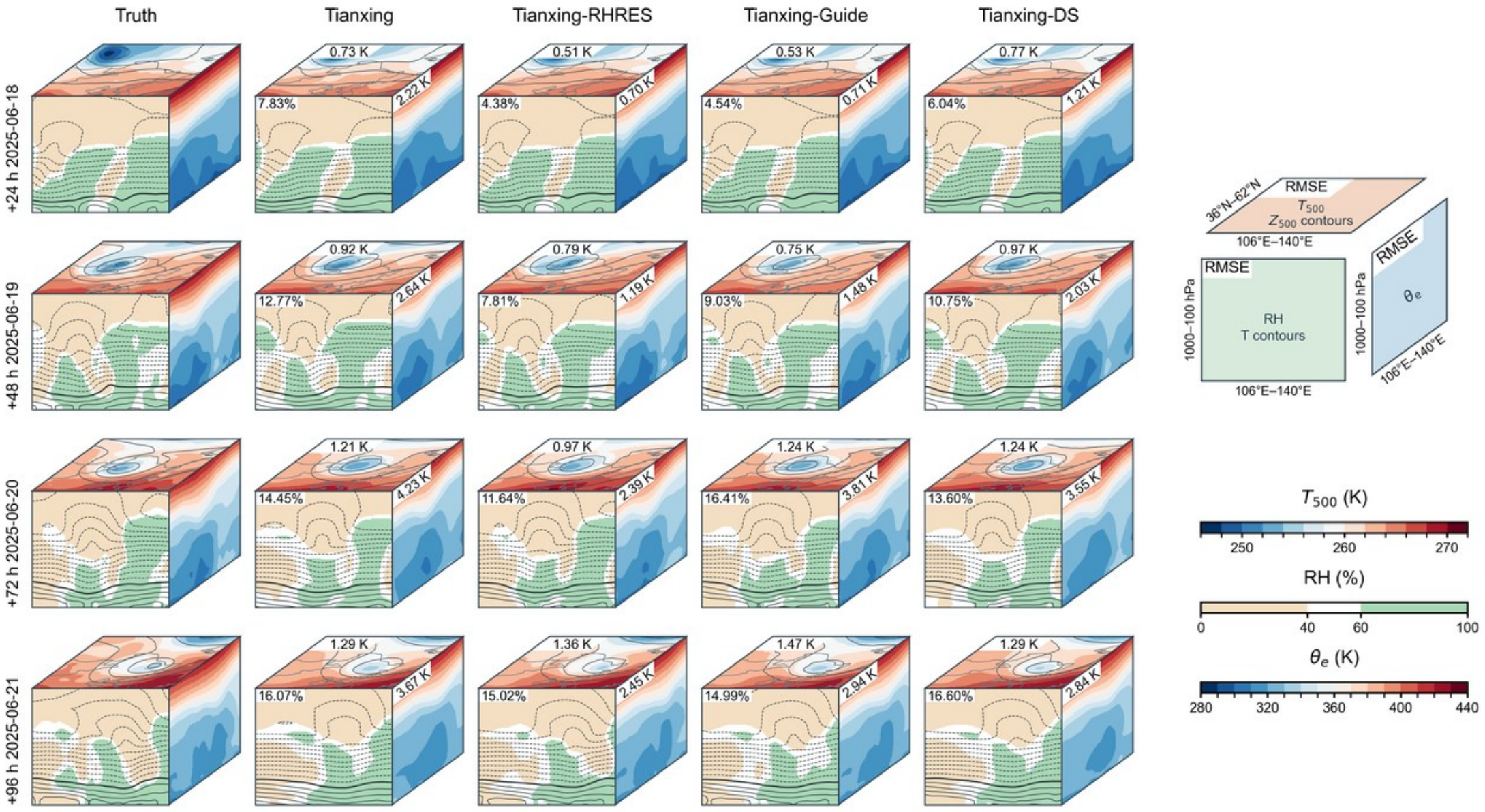

**Fig. S7 Horizontal and vertical structure of the Northeast China cold vortex during 18 – 21 June 2025.** The first column shows the MPAS reference fields, and the remaining columns show model forecasts initialized at 00 UTC on 17 June. Rows correspond to lead times from +24 to +96 h at 24-h intervals. Shading and contours on the top face represent 500 hPa temperature and geopotential height, respectively. Shading and contours on the front face show the relative humidity and temperature cross-sections, respectively, and shading on the right face shows the equivalent potential temperature cross-section. Values on each face of the forecast panels indicate the RMSE of the corresponding shaded variable. Tianxing-RHRES, Tianxing-Guide, and Tianxing-DS were evaluated against MPAS data at the same valid times, whereas Tianxing was evaluated against the corresponding ERA5 reanalysis data.

## 3.6 Decomposition of temperature forecast errors in the heatwave ablation experiments

Figure S8 shows how replacing background features affects the mean squared error (MSE) of daily maximum 2 m temperature during the heatwave. Total MSE increases in every replacement experiment relative to Tianxing-RHRES. Among the single-branch replacements, W/o 1° yields the largest increase, at 135.5%. Simultaneously replacing both convolutional branches and the global self-attention branch increases total MSE by 200.6%, exceeding the increase in any single-branch replacement experiment. Across the four single-branch experiments (W/o 1°, W/o 3°, W/o 7° and W/o 10°), the share of the MSE increase attributable to spatial-pattern differences rises progressively, whereas the share attributable to the mean temperature bias declines. These results indicate that background features with different spatial extents have distinct influences on the regional mean temperature and the spatial distribution of the temperature field.

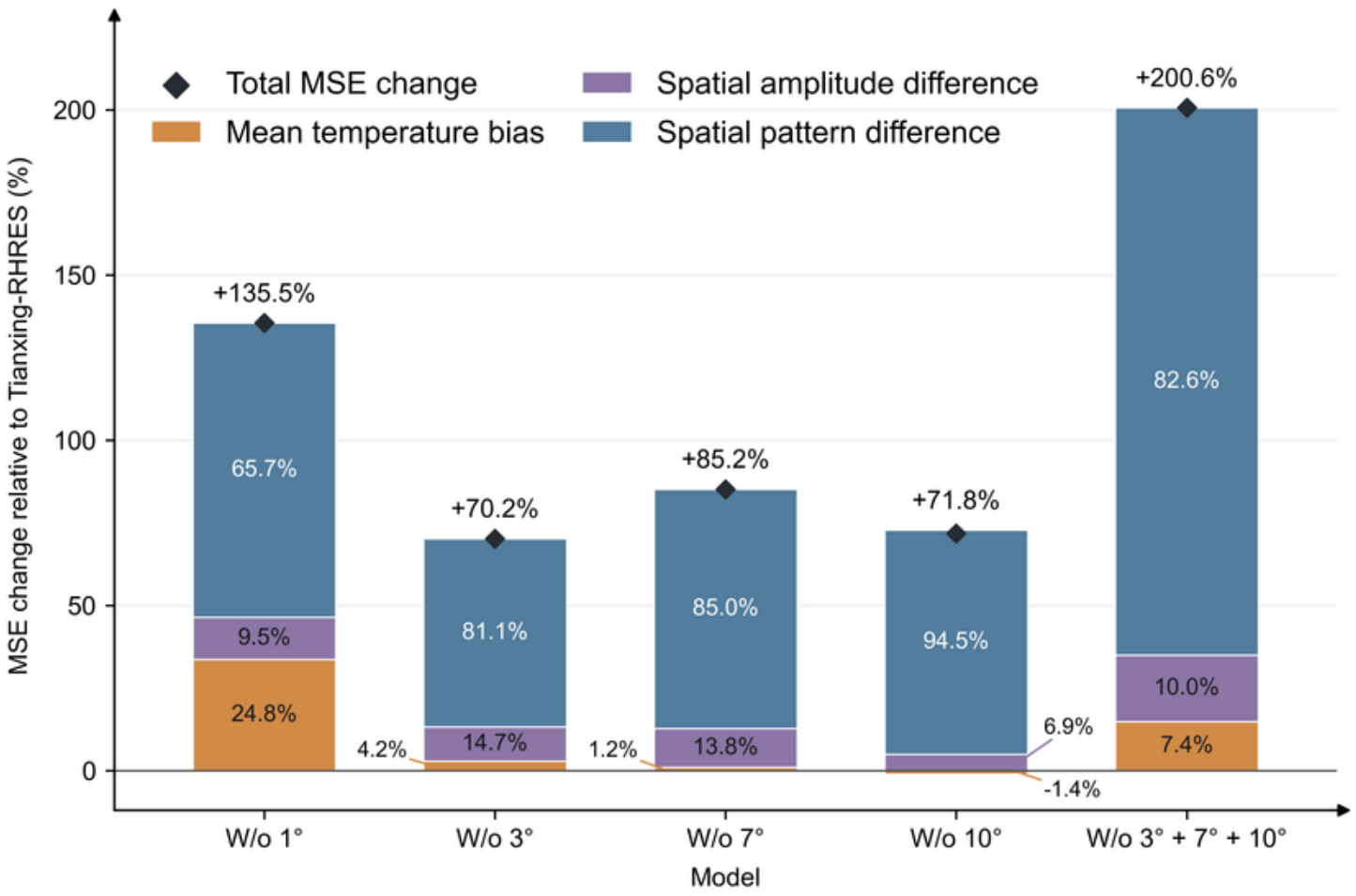

**Fig. S8 Effects of the different background encoding branches on heatwave temperature-field forecast errors.** Black diamonds and values above the bars indicate the relative increase in total mean squared error in each replacement experiment compared with Tianxing-RHRES. Orange, purple, and blue bar segments show the increments in the components associated with mean temperature bias, differences in the amplitude of spatial variability, and spatial-pattern differences, respectively. Percentages give each component’s share of the total MSE increase. Negative values indicate that a decrease in the corresponding component offsets part of the overall error increase.

# 4 Model architectures

## 4.1 Tianxing-RHRES

Tianxing-RHRES extracts high-resolution regional features through variable encoding and spatiotemporal embeddings. The regional encoder processes upper-air and surface variables separately. The upper-air branch uses three-dimensional convolutions to extract vertical and horizontal features and performs vertical aggregation using channel-wise learnable weights over pressure levels. The surface branch concatenates surface variables with static orography and the land–sea mask and encodes them using two-dimensional convolutions. The two feature streams are concatenated and projected, after which spatial and temporal encodings are added to obtain the regional features $R_t$. The spatial encoding uses Fourier positional features based on latitude and longitude. Coordinates normalized to $[-1,1]$ are concatenated with their sine and cosine features at frequencies of 1, 2, and 4, passed through a learnable projection, and added to the regional features. The temporal encoding consists of periodic encodings of the time of day and day of year, together with learnable time-lag embeddings.

## 4.2 Tianxing-DS

Tianxing-DS downscales the regional subset of Tianxing’s 0.25° forecast field to 0.1° resolution. The model retains the upper-air vertical encoding, two-dimensional surface encoding, and spatiotemporal embeddings of Tianxing-RHRES. However, it encodes high-resolution orography and the land–sea mask separately from the meteorological variables and adds the resulting features to the meteorological features. Spatial correspondence is established using positional encodings for both grids and relative positional encodings of patch centers. The fused features pass through an encoder–processor–decoder to directly produce the high-resolution regional field at the target time, followed by convolutional refinement using the native-grid static fields. The model does not depend on historical regional states. Instead, the forecast at each lead time is obtained by cropping and independently downscaling the Tianxing global forecast field at the corresponding valid time.

## 4.3 Tianxing-Guide

Like Tianxing-RHRES, Tianxing-Guide takes two high-resolution regional fields separated by 6 h as input and uses an encoder–processor–decoder to predict the regional state increment over the next 6 h. For guidance, it uses only the regional subset of Tianxing’s forecast valid at the target time, without using earlier Tianxing fields. Historical regional fields and the guidance field are encoded separately on their native grids to produce feature grids at the same scale. Variable encoding and spatiotemporal embeddings follow the basic design of Tianxing-RHRES. After relative positional encodings of patch centers are added, cross-attention injects the target-time guidance features into the features of both regional input frames, replacing the multiscale global background encoding and gated residual fusion used in Tianxing-RHRES. The model then applies the same residual forecasting approach: the predicted increment is added to the latest high-resolution regional field to obtain the forecast for the next time step.

## 4.4 CTRL

CTRL is a regional autoregressive control model without global background input. It takes two 0.1° regional atmospheric fields 6 h apart as input. Its variable encoding and spatiotemporal embeddings are the same as those of Tianxing-RHRES. Features from the two historical time steps are concatenated along the channel dimension and projected. Orography and the land–sea mask are mapped to the same feature dimension through a separate patch encoder and added element-wise to the temporally fused features. The fused features pass through an encoder–processor–decoder to produce the regional state increment over the next 6 h. This increment is added to the latest regional field to obtain the next forecast. The forecasts are then fed back into the input sequence to generate successive autoregressive predictions.

# 5 Training details

Single-step training used the AdamW optimizer with momentum parameters $\beta_1 = 0.9$ and $\beta_2 = 0.95$, a weight decay of 0.05, and a batch size of 2. The learning rate increased linearly to $2 \times 10^{-4}$ over the first two epochs and then decreased to $10^{-6}$ using cosine annealing. We clipped the global $L_2$ norm of the gradients at 1.0.

During the 24-h fine-tuning stage, the learning rate was reduced from $10^{-5}$ to $10^{-6}$ using cosine annealing. The 48-h stage started from the weights obtained in the 24-h stage and used a fixed learning rate of $10^{-6}$. Neither stage used learning-rate warm-up, and the AdamW optimizer was reinitialized at the start of each stage. Tianxing-DS and Tianxing-Guide used the same training settings as Tianxing-RHRES and both underwent successive stages of 24-h and 48-h multi-step fine-tuning.